\documentclass[aps, prx, reprint, longbibliography]{revtex4-2}
\usepackage{xr-hyper, hyperref, graphicx, amsmath, amssymb, xcolor}

\newcommand{\Yup}{Y_{\uparrow}}
\newcommand{\Ydn}{Y_{\downarrow}}
\newcommand{\um}{\,\mu\mathrm{m}}

\begin{document}

\title{Inverse design of graphene-based subwavelength photothermoelectric detectors}

\author{Mikhail Lukianov}
\author{Dmitry Svintsov}
\author{Kirill Kapralov}
\email{kapralov.kn@phystech.edu}
\affiliation{Center for Photonics and 2D Materials, Moscow Institute of Physics and Technology, Dolgoprudny 141700, Russia}

\begin{abstract}
Graphene photodetectors with geometrically designed metal contacts provide a zero-bias photothermoelectric response and are now realized systematically from the infrared to the sub-terahertz range. Still, their contact geometry is chosen intuitively or by parameter sweeps, which become computationally expensive as the number of design parameters grows. Here, we develop an adjoint inverse-design pipeline for subwavelength detector arrays that couples the quasistatic electrodynamics of the patterned graphene-metal sheet, the heat flow in the sheet and the substrate, and the photocurrent generation described by the Shockley-Ramo theorem. We apply it to maximize the photocurrent per unit area of a 130~GHz graphene detector and find simple rules for its geometry. The sharpest source tip, set on a thin rod, should face the drain as closely as lithography allows, and the cell should match the sheet impedance to its electromagnetic environment, which brings the absorption to its matching limit. Surprisingly, a small gap does not cancel the signal, because the photocurrent is set by current-weighted edge temperatures rather than by peak temperatures. Beyond the photocurrent, the pipeline can be used to optimize subwavelength photothermoelectric detectors for other figures of merit, such as the noise-equivalent power or the responsivity averaged over a frequency band.
\end{abstract}

\maketitle

Fast and sensitive room-temperature detection of terahertz (THz) and infrared radiation is in demand for wireless communications, imaging and spectroscopy~\cite{Maiwald2023,Koppens2014}. Graphene and other two-dimensional (2D) materials have attracted significant interest for such detectors, as they combine broadband absorption with an ultrafast electronic response~\cite{Koppens2014}. In graphene, absorbed radiation heats the electrons, and the temperature gradient across a junction of regions with different Seebeck coefficients drives a photothermoelectric (PTE) current~\cite{Xu2010,Gabor2011,Song2011}. This leads to a zero-bias response with high sensitivity at room temperature, as demonstrated in the THz range~\cite{Cai2014,Castilla2019}. A non-zero net signal, however, requires broken symmetry, and the simplest way to break it is represented by the geometry of the contacts alone~\cite{Semkin2023}, as an alternative to p-n doping~\cite{Castilla2019} and dissimilar metals~\cite{Cai2014}.

In this case, the photovoltage appears because the two contacts of a channel are heated differently, so that no chemical doping is required and the approach is compatible with scalable chemical vapor deposited graphene~\cite{Semkin2023,Semkin2026}. Indeed, zero-bias detectors with wedge-shaped~\cite{Semkin2023,Semkin2025}, metasurface~\cite{Semkin2025,Koepfli2024,Wei2020,Wei2023} and antenna-coupled~\cite{Hong2023,Jiang2023,Tong2015,Titova2026} metal contacts have been demonstrated from the mid-infrared to the sub-THz range. They already enable reconstructive polarimetry~\cite{Semkin2026} and a packaged sub-THz detector with a bandwidth above 43~GHz~\cite{Titova2026}. Thus, such detectors now work systematically and not only as proofs of concept. Still, their performance remains below that of established detector technologies~\cite{Rogalski2019}.

While the physics of these detectors is well established, the same is not true for their design: so far, the contact geometry has been chosen by physical intuition and by few-parameter sweeps. For example, Semkin \textit{et al.}~\cite{Semkin2025} set the cell length, the wedge width and the gap by a series of simulations that maximized the absorbance in graphene. Other designs rely on antenna engineering~\cite{Titova2026,Hong2023}, on analytical scaling laws for gate-defined junctions~\cite{Antidormi2021}, or on gradient-free optimization of waveguide devices~\cite{MolaeiYeznabad2024}. Complex inverse design requires varying many parameters at once, and a sweep then becomes computationally too expensive, as it samples only cuts of the parameter space~\cite{Campbell2019}.

In nanophotonics, this problem is solved by adjoint methods, where the gradient of the objective with respect to all parameters costs one additional linear solve~\cite{Molesky2018,Jensen2011,LalauKeraly2013}. The figure of merit of a PTE detector, however, is not optical. The photocurrent results from a chain of three processes, i.e., absorption of the near field, heat transport and photocurrent generation, each of which depends on the contact geometry.

\begin{figure*}[ht!]
  \centering\includegraphics[width=\textwidth]{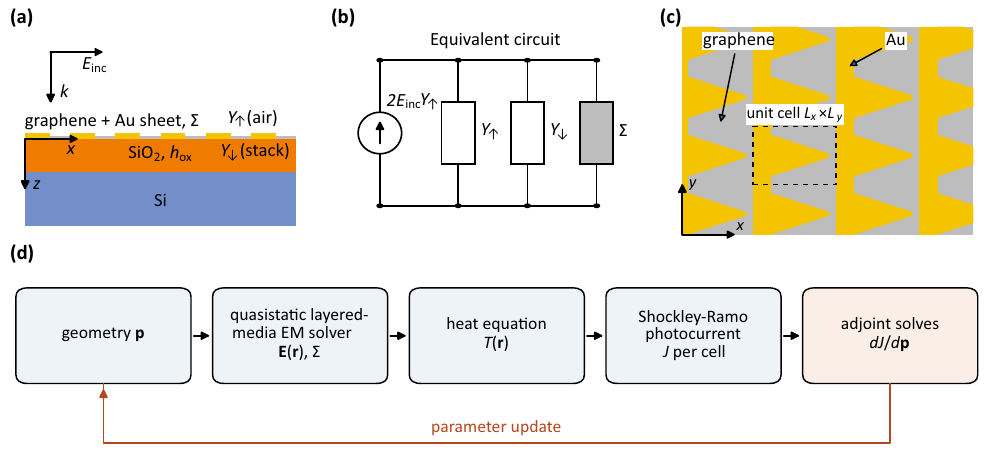}
    \caption{\textbf{Model and inverse-design pipeline.} (a) Periodic graphene sheet with Au contacts on SiO$_2$/Si, illuminated by a normally incident wave polarized across the gap. The sheet is coupled to the admittance $\Yup$ of the half-space above and $\Ydn$ of the layered stack below. (b) Equivalent circuit: the incident wave acts as a current source that drives $\Yup$, $\Ydn$ and the effective sheet admittance $\Sigma$ in parallel. (c) Top view of the array. Au strips (sources) carry triangular teeth with rounded tips that face the next strip (drain) across graphene. (d) Pipeline. The field, temperature and photocurrent problems are solved in sequence, and the adjoint problems in the reverse order; the gradients drive the geometry update.
    }
	\label{fig:pipeline}
\end{figure*}

Here, we develop an adjoint inverse-design pipeline that follows this chain for subwavelength periodic detectors (Fig.~\ref{fig:pipeline}). We apply it to the cell of a 130~GHz graphene detector~\cite{Titova2026}, a frequency within the D band of emerging wireless links~\cite{Maiwald2023}. As the objective we choose the photocurrent per unit area, but the approach applies equally to the other figures of merit, such as responsivity, the noise-equivalent power or the signal-to-noise ratio. Along the way, the optimization shows which features of the geometry make a detector good. Most surprisingly, the optimal designs place the sharpest source tip as close to the drain as lithography allows, while the sheet impedance of the array is matched to its electromagnetic environment.

\begin{figure*}[ht!]
  \centering\includegraphics[width=\textwidth]{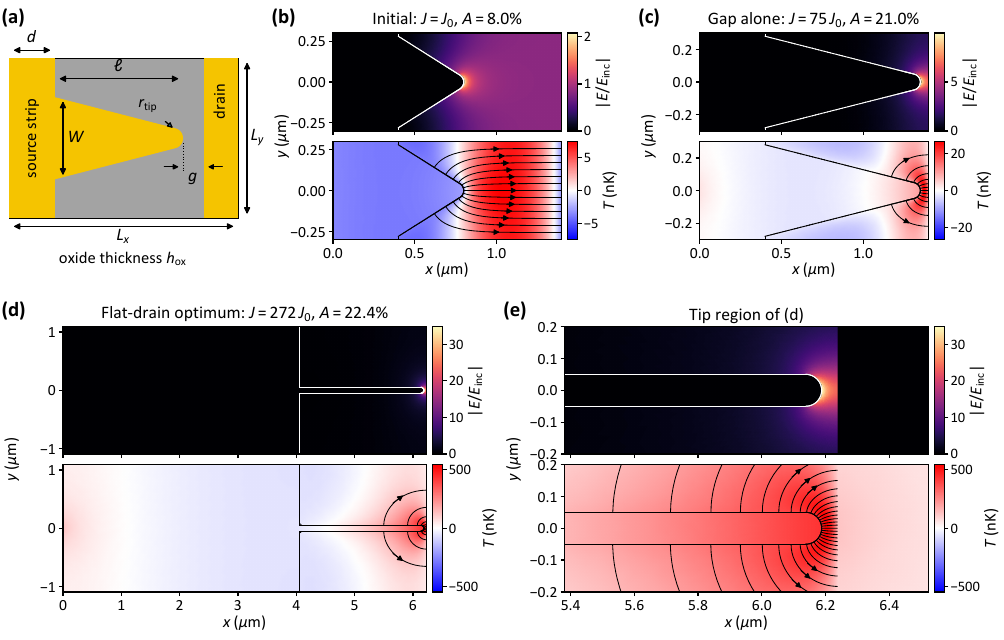}
    \caption{\textbf{Optimization with a flat drain.} (a) Cell geometry with the optimized parameters: the gap $g$, the tip radius $r_{\rm tip}$, the base width $W$ and the length $\ell$ of the tooth, the period $L_y$, the strip width $d$ and the oxide thickness $h_{\rm ox}$, with $g,r_{\rm tip}\geq50$~nm. A thin rod corresponds to $W=2r_{\rm tip}$. (b)-(e) Local field $|E/E_{\rm inc}|$ (left), with the absorbed fraction $A$ in the panel title, and temperature $T$ with the cell mean removed (right), at an incident intensity of 1~W\,m$^{-2}$. In the temperature maps, solid lines with arrows show the weighting current $\mathbf{j}_w$ in graphene, with equal current between neighboring lines; thin lines mark the Au edges. (b) Initial design, $g=600$~nm, $J=J_0$. (c) The same cell with only the gap closed to 50~nm, $J=75J_0$. (d) Flat-drain optimum, $J=272J_0$: a 100~nm Au rod on a wide strip, $g=r_{\rm tip}=50$~nm and $h_{\rm ox}=5\um$. (e) Zoom of (d) on the source tip and the drain face of the next cell.
    }
	\label{fig:flat}
\end{figure*}

We consider a doubly periodic array of cells $L_x\times L_y$ in a graphene sheet at $z=0$, with air above and a SiO$_2$ layer of thickness $h_{\rm ox}$ on Si below [Fig.~\ref{fig:pipeline}(a)]. Each cell contains an Au strip of width $d$ with a tooth (a rod of length $\ell$ ending in a tip of radius $r_{\rm tip}$) that faces the next strip across a gap $g$. The cells form a series chain along $x$, and the light is polarized along the tooth. We use typical material values: Drude graphene with carrier density $10^{12}$~cm$^{-2}$ and relaxation time 50~fs (sheet resistance 1.58~k$\Omega$), Seebeck coefficient $S=100\,\mu$V/K, thermal conductivity 600~W\,m$^{-1}$K$^{-1}$, 50~nm Drude Au with zero Seebeck coefficient, $\varepsilon_{\rm ox}=3.9$, $\varepsilon_{\rm Si}=12$.

{\it Electrodynamics.} The largest cell considered here is below 12~$\mu$m, while the wavelength in Si at 130~GHz is 666~$\mu$m. In this case, only the cell-averaged field $E_0\hat{\mathbf{x}}$ couples to the incident wave, and all other spatial harmonics of the field are quasistatic near fields. We therefore adopt a quasistatic model of the sheet, in which the in-plane field is $\mathbf{E}=E_0\hat{\mathbf{x}}-\nabla\psi$ and $\psi(\mathbf{r})$ is the periodic part of the electric potential. The sheet current $\mathbf{j}=\sigma(\mathbf{r})\mathbf{E}$, where $\sigma$ is the local sheet conductivity of graphene or Au, obeys the continuity equation
\begin{equation}
\nabla\cdot\left[\sigma(\mathbf{r})\left(E_0\hat{\mathbf{x}}-\nabla\psi\right)\right]=i\omega\rho,
\label{eq:cont}
\end{equation}
where $\rho(\mathbf{r})$ is the sheet charge density. The charge and the potential are linked by the electrostatics of the air above and of the SiO$_2$/Si stack below, which is local for each spatial harmonic, $\rho_{\mathbf{q}}=\varepsilon_0q\,[1+\varepsilon_b(q)]\,\psi_{\mathbf{q}}$. Here $\rho_{\mathbf{q}}$ and $\psi_{\mathbf{q}}$ are the Fourier components with a reciprocal-lattice wave vector $\mathbf{q}$, and $\varepsilon_b(q)$ is the effective permittivity of the oxide on Si. We solve Eq.~(\ref{eq:cont}) by finite elements and apply this Coulomb law by fast Fourier transform.

Within this model, the patterned sheet acts on the incident wave as a uniform sheet with the effective admittance
\begin{equation}
\Sigma=\frac{\langle j_x\rangle}{\langle E_x\rangle},
\end{equation}
i.e., the mean current divided by the mean field. Physically, the near fields only redistribute the current within the cell, and the radiated wave is produced by the mean current alone. This leads to the equivalent circuit of Fig.~\ref{fig:pipeline}(b), where the sheet is a load in parallel with the admittances $\Yup$ and $\Ydn$ of the media above and below it: $E_0=tE_{\rm inc}$ with $t=2\Yup/(\Yup+\Ydn+\Sigma)$, and the absorbed fraction is ${\rm Re}\,\Sigma\,|t|^2/Y_0$. It is instructive to find the maximum of this fraction,
\begin{equation}
A_{\max}=\frac{{\rm Re}\,\Yup}{{\rm Re}\,\Yup+{\rm Re}\,\Ydn},\quad \text{at}\quad \Sigma_{\rm opt}=(\Yup+\Ydn)^*,
\label{eq:match}
\end{equation}
which is 22.4\% for a sheet on Si ($\Ydn\approx\sqrt{12}\,Y_0$) illuminated from air~\cite{Thongrattanasiri2012,UniversalAbs2015,Kapralov2026}. Metal contacts concentrate the field in the narrow graphene sections~\cite{Nikulin2021,Kapralov2026}, so that the cell geometry allows one to tune $\Sigma$ toward $\Sigma_{\rm opt}$.

{\it Heat.} The absorbed power density $q=\tfrac12{\rm Re}\,\sigma|\mathbf{E}|^2$ heats both graphene and Au. We adopt a model of the lattice temperature $T$ that couples lateral conduction in the sheet with three-dimensional conduction in the oxide and Si:
\begin{equation}
-\nabla\cdot(K\nabla T)+\mathcal{Y}_{\rm sub}T=q-\langle q\rangle,
\end{equation}
where $K$ is the sheet thermal conductance of graphene or Au. The heat flux into the substrate is described by the nonlocal operator $\mathcal{Y}_{\rm sub}(k)=\kappa_{\rm ox}k\,(\kappa_{\rm Si}+\kappa_{\rm ox}\tanh kh_{\rm ox})/(\kappa_{\rm ox}+\kappa_{\rm Si}\tanh kh_{\rm ox})$, which is the exact thermal admittance of the oxide on Si for a temperature harmonic $k$. The mean heating of the array raises the temperature of the source and the drain alike, produces no current, and is therefore removed. Importantly, the metal is not held at the ambient temperature: Au absorbs part of the power and spreads heat over the cell. Physically, lateral conduction and the heat sink to the oxide balance at the length $K/\kappa_{\rm ox}$, which is about 130~nm in graphene, comparable to the length used in Ref.~\onlinecite{Semkin2025}, and 6.7~$\mu$m in Au. Thus, graphene keeps its heat near the place where it is absorbed, while Au spreads it over the whole cell.

{\it Photocurrent.} The short-circuit current per cell follows from the Shockley-Ramo theorem~\cite{SongLevitov2014},
\begin{equation}
I=-S\int_{\rm gr}\mathbf{j}_w\cdot\nabla T\,dA,\qquad \mathbf{j}_w=\sigma_{\rm dc}\nabla U,
\label{eq:ramo}
\end{equation}
where $\mathbf{j}_w$ is the weighting current and $\sigma_{\rm dc}$ is the dc sheet conductivity. The weighting potential $U$ obeys $\nabla\cdot(\sigma_{\rm dc}\nabla U)=0$ with a unit voltage drop per period, $U(x+L_x,y)=U(x,y)+1$, and periodicity in $y$. In other words, $\mathbf{j}_w$ is the current pattern of the cell at a unit bias. Physically, photocurrent is collected only where the temperature gradient runs along this pattern. Integrating Eq.~(\ref{eq:ramo}) by parts over the graphene region, one obtains $I=SG_{\rm dc}\,\Delta T_{\rm eff}$, where $G_{\rm dc}=\int\sigma_{\rm dc}|\nabla U|^2dA$ is the cell conductance and
\begin{equation}
\Delta T_{\rm eff}=\langle T\rangle_{s}-\langle T\rangle_{d}
\label{eq:dteff}
\end{equation}
is the difference between the source and drain edge temperatures, each averaged with the weighting current $\mathbf{j}_w\cdot\mathbf{n}$ that crosses the edge. As the objective, we take the photocurrent per unit area at an incident intensity of 1~W\,m$^{-2}$, $J=I/(L_xL_y)$, and quote it relative to $J_0$ of the initial design.

\begin{figure}[ht!]
  \centering\includegraphics[width=\columnwidth]{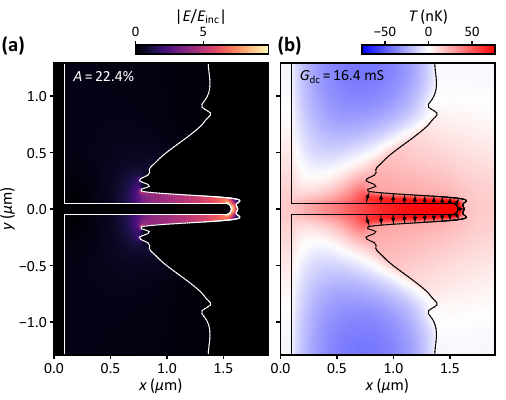}
    \caption{\textbf{Final design with a free-form drain, $J=509J_0$.} (a) Local field $|E/E_{\rm inc}|$ and (b) temperature $T$ with weighting-current lines, as in Fig.~\ref{fig:flat}. The drain shape (21 B-spline coefficients, knots every 50~nm) is optimized jointly with the rod length $\ell$, the period $L_y$, the strip width $d$ and $h_{\rm ox}$, while $g=r_{\rm tip}=50$~nm and $W=2r_{\rm tip}$ are fixed; the source-drain clearance is at least 50~nm everywhere. The weighting current crosses the 50~nm slot along both sides of the rod, so that photocurrent is generated not only at the tip.
    }
	\label{fig:free}
\end{figure}

\begin{figure}[ht!]
  \centering\includegraphics[width=\columnwidth]{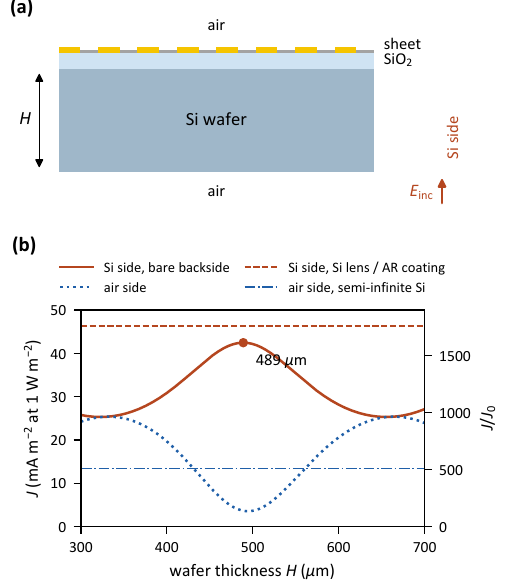}
    \caption{\textbf{Illumination through the substrate.} (a) Layered structure with a Si wafer of thickness $H$ and air on both sides; the light arrives from the Si side. (b) Photocurrent density of the final design versus the wafer thickness. The solid line corresponds to illumination from the Si side through a bare backside, and the dotted line to illumination from air. The dashed line shows illumination from semi-infinite Si, i.e., without a backside reflection, as for a chip on a Si lens or a wafer with an anti-reflection coating; here $J$ is given per unit intensity inside Si. The dash-dotted line shows illumination from air on semi-infinite Si. The right axis gives $J/J_0$.
    }
	\label{fig:si}
\end{figure}

{\it Adjoint optimization.} All three problems are linear in their states, which allows one to obtain the gradient of $J$ with respect to all geometric parameters $\mathbf{p}$ at the cost of one adjoint solve per problem~\cite{LalauKeraly2013}. The adjoint problems are solved in the reverse order [Fig.~\ref{fig:pipeline}(d)]: heat first, since $I$ depends on $T$ directly, then optics, since $\psi$ enters both the heat source and the coupling $t$, and finally the dc problem. In this case, the derivative with respect to each parameter reduces to a re-assembly of the operators with frozen states. Thus, the cost of a design step does not grow with the number of parameters, which is up to 27 here. The adjoint gradients agree with finite differences to $6\times10^{-5}$, and $J$ changes by at most 0.15\% on a twice finer mesh. We update the cell parameters by projected BFGS, and the free-form drain by a trust-region method~\cite{NocedalWright2006} that keeps the source-drain distance at or above 50~nm, the assumed lithography limit; the cell is remeshed after every accepted step. The adjoint equations and both optimizers are detailed in the Supplementary Material.

We start from a cell based on the device of Ref.~\onlinecite{Titova2026}: a triangular tooth with a 50~nm tip radius and a 600~nm gap in a $1.40\times0.60\um$ cell on 300~nm of SiO$_2$ (Fig.~\ref{fig:flat}(b)). It absorbs only 8\% of the incident power, and the photocurrent density is $J_0=0.026$~mA\,m$^{-2}$ at 1~W\,m$^{-2}$. Closing the gap alone to 50~nm, with all other parameters fixed, raises $J$ 75-fold [Fig.~\ref{fig:flat}(c)]. Every stage of the chain gains: the peak field grows from 2.1 to 10 times the incident field, the absorption from 8.0\% to 21.0\%, $\Delta T_{\rm eff}$ 29-fold, and the cell conductance 5.4-fold. Close contacts are known to enhance the local field~\cite{Castilla2019,Guo2020,Ma2020}. Our model confirms these observations and shows that this enhancement is what raises the thermoelectric photocurrent.

Having checked the effect of the gap, we proceed to the adjoint optimization of the full cell [parameters in Fig.~\ref{fig:flat}(a)]. It drives the gap and the tip radius to their 50~nm bounds and converts the tooth into a 100~nm rod, 2.13~$\mu$m long, on a 4.05~$\mu$m strip [Fig.~\ref{fig:flat}(d)]. This flat-drain optimum gives $J=272J_0$. Two mechanisms act here. First, the absorption reaches the 22.4\% ceiling of Eq.~(\ref{eq:match}). In the quasistatic limit, the Au carries the drive of a whole period to the gap, so that $\Sigma$ grows with the cell aspect ratio; the optimizer sets $L_x\times L_y=6.24\times2.19\um$ and thereby matches the sheet to its environment, ${\rm Re}\,\Sigma=4.2\,Y_0$. Second, at fixed absorption the thin rod acts as a thermal resistor between the hot tip and the wide strip, which raises $\Delta T_{\rm eff}$ 1900-fold over the initial design. 

Surprisingly, a 50~nm gap does not cancel the photocurrent, although the hot spot in the gap adjoins both contacts [Fig.~\ref{fig:flat}(e)]. The reason is twofold. First, the thin rod isolates the tip thermally, whereas the drain face belongs to the wide strip of the next cell, which spreads heat over the whole period. As a result, the drain face stays much cooler than the tip. Second, by Eq.~(\ref{eq:dteff}), the photosignal is set by weighted temperatures rather than by peak ones. The weighting current leaves the source mainly through the tip, so that $\langle T\rangle_s$ is close to the tip temperature. At the drain, the same current enters over a wide face, and $\langle T\rangle_d$ is well below the temperature at its center. A smaller gap also gives a stronger field and more heat, which outweighs the reduction of the temperature contrast.

Next, we free the shape of the drain, represented by a symmetric B-spline with knots every 50~nm, and optimize it together with the rod length, $L_y$, $d$ and $h_{\rm ox}$, keeping $g=r_{\rm tip}=50$~nm. Figure~\ref{fig:free} shows the resulting design: the drain wraps the outer 0.8~$\mu$m of a 1.48~$\mu$m rod in a slot with 50~nm gaps on both sides, and the strip shrinks to 0.37~$\mu$m. This final design gives $J=509J_0$ at the same 22.4\% absorption in a 2.8 times smaller cell. Here the gain comes from the conductance. Photocurrent is now generated not only at the tip but along both sides of the rod, which raises $G_{\rm dc}$ 4.2-fold. The price is a lower temperature difference: $\Delta T_{\rm eff}$ falls to 0.17 of its flat-drain value, because the rod sheds heat into the nearby drain. The PTE photocurrent at metal-graphene and metal-semimetal interfaces~\cite{Tielrooij2015,Cai2025} and the thermoelectric response of heated contacts~\cite{Cai2015} support this picture, in which the current is generated at the metal-graphene boundary.

Finally, we consider illumination through the substrate (Fig.~\ref{fig:si}). Planar antennas on a dielectric half-space receive mainly from the substrate side~\cite{BrewittTaylor1981}, and THz detectors are often coupled through a Si lens~\cite{Filipovic1993,Tong2015,Joint2024,Titova2026}. For our sheet, the Si does more than focus the light. The drive now acts through $\Ydn$, so that the absorption ceiling of Eq.~(\ref{eq:match}) rises to ${\rm Re}\,\Ydn/({\rm Re}\,\Yup+{\rm Re}\,\Ydn)=77.6\%$. At the same time, the matching condition $\Sigma_{\rm opt}=(\Yup+\Ydn)^*$ does not depend on the side the light comes from. Hence the design optimized for air-side illumination is also optimal from the Si side. Remarkably, $J$ grows 3.46-fold for every design ($\sqrt{12}$ in the thin-oxide limit) and the final design reaches $1760J_0$ with the intensity measured in Si.

For a real wafer with a bare backside, the air-Si interface turns the wafer into a Fabry-P\'erot resonator, as in cavity-assisted sub-THz detectors~\cite{Lei2026,Soundarapandian2026,delaBastida2025}. The photocurrent oscillates with a period of half a wavelength in Si (333~$\mu$m) and peaks at $H=489\um$, near three quarters of a wavelength [Fig.~\ref{fig:si}(b)]. There, $J=42.5$~mA\,m$^{-2}$ at 1~W\,m$^{-2}$, i.e., $1613J_0$. The peak is broad: $J$ stays within 1\% of its maximum between 476 and 502~$\mu$m. Air-side illumination behaves in the opposite way and is weakest near this thickness.

The optimized designs suggest three rules for PTE detectors with geometrically designed contacts. First, the sharpest source tip should be placed as close to the drain as lithography allows. Second, the tip should sit on a thin rod that isolates it thermally from the wide part of the contact. Third, the cell should be shaped so that the sheet admittance reaches $\Sigma_{\rm opt}$ of Eq.~(\ref{eq:match}). Notably, a large part of the gain does not require complex shapes: closing the gap alone and illuminating through a Si lens gives about $260J_0$, and the flat-drain cell reaches more than half of the photocurrent of the free-form design. With the same lens, the full inverse design gives $1760J_0$, i.e., a further factor of 6.8. In previous sharp-flat designs, the source-drain gap was 150~nm~\cite{Semkin2025} to 600~nm~\cite{Titova2026}, and the geometry was set by absorption or antenna considerations. Even the 50~nm limit assumed here is conservative, as asymmetric electrode gaps below 15~nm have been fabricated~\cite{Beesley2014}.

In Ref.~\onlinecite{Kapralov2026}, it was shown that metal contacts concentrate the field in 2D systems and allow one to match their impedance; here these effects are combined with heat transport and current collection. In Ref.~\onlinecite{Semkin2025}, a two-dimensional heat model was solved with the metal held at the ambient temperature, so that the photocurrent was generated only by the nonuniformity of the graphene conductivity. In our case, Au absorbs part of the power and is heated as well, and the photocurrent is generated at the metal-graphene boundary, where the Seebeck coefficient changes most sharply. Of course, the present model uses typical material parameters and a lattice temperature, and the predicted gains call for experimental confirmation, which is the natural next step. Antenna resonances may raise the photocurrent further, but they lie beyond the subwavelength limit and require a separate study with a full-wave model.

In summary, we have developed an adjoint inverse-design pipeline for subwavelength PTE detectors that follows absorption, heat transport and Shockley-Ramo current collection. For a 130~GHz graphene detector cell, the optimized designs reach the absorption limit set by impedance matching, and a free-form drain nearly doubles the photocurrent of the flat-drain optimum. We have shown that a smaller gap leads to a larger photocurrent, although the hot spot in the gap adjoins both contacts. Physically, the thin rod keeps the source tip much hotter than the nearby drain, and the signal is set by current-weighted edge temperatures rather than by peak ones. This leads to simple design rules: a sharp tip on a thin rod close to the drain, and a matched sheet admittance. We anticipate that the approach will be useful for other subwavelength detector arrays, also when they are optimized for the responsivity or the noise-equivalent power.

{\it Acknowledgement.} This work was supported by the grant No. 25-29-20273 of the Russian Science Foundation.

{\it Competing interests.} The authors declare no competing interests.

\bibliography{refs}

\end{document}